\documentclass[11pt]{article}

\usepackage[utf8]{inputenc}
\usepackage[T1]{fontenc}
\usepackage{lmodern}
\usepackage{amsmath,amssymb,amsthm}
\usepackage{graphicx}
\graphicspath{{figures/}}
\usepackage{booktabs}
\usepackage{microtype}
\usepackage[hidelinks]{hyperref}

\usepackage[round]{natbib}

\makeatletter
\renewcommand\paragraph{\@startsection{paragraph}{4}{\z@}%
  {3.25ex \@plus1ex \@minus.2ex}{-1em}%
  {\normalfont\normalsize\itshape}}
\makeatother

\usepackage{amsmath}
\usepackage{algorithm}
\usepackage{algpseudocode}
\usepackage{graphicx}
\usepackage{tikz}
\usetikzlibrary{arrows.meta}
\usepackage{cleveref}
\usepackage[raggedright]{titlesec}

\newtheorem{remark}{Remark}

\title{Portfolio-Implied Contests,\\
       with an Application to Tail Risk}
\author{Peter Cotton}
\date{First version: June 25, 2026. This version: November 20, 2026.}

\newcommand{\E}{\mathbb{E}}
\newcommand{\Prob}{\mathbb{P}}
\newcommand{\R}{\mathbb{R}}
\DeclareMathOperator*{\argminop}{arg\,min}
\DeclareMathOperator*{\argmaxop}{arg\,max}

\newtheorem{theorem}{Theorem}
\newtheorem{proposition}{Proposition}
\newtheorem{lemma}{Lemma}

\begin{document}
\maketitle

\begin{abstract}
We use a recently developed contest inversion algorithm as a device for portfolio
construction and augmentation, and in particular we demonstrate how an investor can
inject views about tail dependence into an existing portfolio by this means. Each
asset is a runner in a Thurstone race whose noisy performances may be correlated
through factor or hierarchical structure, and its weight is the probability that it
finishes first. A fast deterministic inverse recovers abilities from benchmark
weights, and a simulation re-runs the race under new dependence. Neither inverts a
covariance or solves an optimization. Given a factor model the cost is linear in the
number of assets, and thousands of names fit in seconds. Near-duplicates split a
position rather than double it. We prove benchmark reproduction, an implied convex
objective and a turnover bound.
\end{abstract}

\section{Introduction}
\label{sec:intro}

We introduce a notion of a portfolio implied contest that scales to hundreds of
thousands of assets and accommodates a moderately general class of covariance
structures (factors, groups, trees).

As an illustration of the utility of this viewpoint we develop \emph{Thurstone
portfolio polishing}.
This novel construction takes an existing allocation on the
simplex, such as a capitalization index or an equal-weight book, and re-tilts it
under a view on dependence.

The vehicle is a race among assets. Each asset
draws a noisy performance, and its weight is the probability that it comes out
best.
The performances may be correlated.
The race can carry factor structure, or
hierarchical structure in the form of blocks, nests or a tree, and it remains fast
to compute and to invert.

The procedure has two steps. Abilities are backed out of the benchmark by a fast
deterministic inverse, so that the race under a reference dependence, itself
independent, factor or hierarchical, reproduces the benchmark weights. The same
abilities are then re-raced under a richer dependence law, and the new winning
probabilities are the polished weights. Neither step inverts a covariance or solves an optimization
(\Cref{sec:method,sec:computation}).

The inverse from weights to abilities is what makes this practical. It is the
inversion of \citet{cotton2026inversion}, which covers independent, factor and hierarchical races at a cost
linear in the number of runners. Any reference law in that family can anchor the
construction. The experiments in this paper use only the independent reference and
the one-factor market reference.

When the reference and target laws agree the benchmark is returned unchanged
(\Cref{rem:fixedpoint}). When they differ, two assets that move together compete
with each other, so a near-duplicate splits a position rather than doubling it
(\Cref{lem:redundancy}). The weights are locally Lipschitz in the correlation,
which bounds turnover (\Cref{thm:smooth}). The target law may be any simulation, so
the race responds to lower-tail dependence that no covariance can encode
(\Cref{lem:tail}). The polished weights solve an implied
mean--(convex-regularizer) problem, $w = \nabla G_S(\theta)$, for any performance
law $S$ (\Cref{thm:objective}).

The construction is loosely analogous to Black--Litterman \citep{black1992},
and could be used in conjunction with it.\footnote{A closer analogy to
Black--Litterman would shift the relative abilities.} Calibration backs abilities out of a
benchmark, as Black--Litterman backs out equilibrium returns, and the tilt then
expresses a view. The view is on how assets move together, with $\phi$ its
confidence. ``These names crash together more than the benchmark assumes'' is a
view of this kind (\Cref{sec:markowitz}).

\Cref{sec:comparison} compares the race with covariance-based allocators. The
race differs from them in two respects: it never inverts the covariance, and it
can respond to tail dependence.

\Cref{sec:choicemodel} reads the race as a model of choice. The race is
Thurstone's model, and capitalization weighting is Luce's: it fixes the ratio of
any two weights whatever else is in the field. The section sets the two against
each other, with the important context that the Capital Asset Pricing Model (CAPM)
supports capitalization weighting on the whole-market universe only.

On the Dow constituents the polished portfolio turns over four to nine times less
than hierarchical risk parity, minimum variance and Schur allocation
(\Cref{sec:experiments}).

\section{The race and the dependence tilt}
\label{sec:method}
\label{sec:model}

This section defines the race, the map between abilities and weights, and the
two-step construction built on it.

Consider a universe of $n$ assets.
Each asset has a latent ability $a_i\in\R$ and
a noisy \emph{performance}
\begin{equation}
  X_i = a_i + \varepsilon_i, \qquad \varepsilon = (\varepsilon_1,\dots,\varepsilon_n)
  \sim S,
  \label{eq:performance}
\end{equation}
where $S$ is any centered joint law, the \emph{simulation} that drives the race,
and may be correlated across assets.

We adopt the convention that the
\emph{minimum} performance wins, so that a smaller ability denotes a stronger
competitor.
Each asset is a \emph{competitor} in the race, and its portfolio weight is
synonymous with its \emph{winning probability},
\begin{equation}
  p_i \;=\; \Prob\!\left( X_i = \min_{k} X_k \right),
  \label{eq:stateprice}
\end{equation}
with any tie split evenly among the tied. Ties have probability zero for a Gaussian
law with positive-definite covariance.

The Gaussian $S = \mathcal{N}(0, \Sigma_\varepsilon)$ is the workhorse, and the
case for which the calibration and smoothness results below are proved.
The construction and the implementation treat $S$ as a black-box sampler, so a
copula with genuine tail dependence, a fat-tailed or skewed law, or a structured
generator are equally admissible (\Cref{lem:tail} and \Cref{rem:anysim}).

\paragraph{The population map.}
Write $\theta = -a$ and $\eta = -\varepsilon$, so a larger $\theta_i$ denotes a
stronger competitor and $\max_i(\theta_i + \eta_i) = -\min_i(a_i + \varepsilon_i)$,
and let
\begin{equation}
  G_S(\theta) = \E\Big[\max_i(\theta_i + \eta_i)\Big], \quad
  \eta = -\varepsilon,\ \ \varepsilon\sim S, \qquad
  W_S(\theta) = \nabla G_S(\theta) \in \Delta,
  \label{eq:popmap}
\end{equation}
so $W_S(\theta)$ is the vector of winning probabilities \eqref{eq:stateprice} (the
gradient identity is \Cref{thm:objective}, for an almost surely unique maximiser).

The reflection $\eta = -\varepsilon$ is
immaterial for a symmetric $S$.
For a skewed or tail-asymmetric law it is what
keeps the maximum in \eqref{eq:popmap} reading the same tail as the minimum in
\eqref{eq:stateprice}.

The forward map $W_S$ takes abilities to weights. Its inverse recovers abilities
from weights, up to an additive constant. Both are computed deterministically, at
cost linear in $n$, by the method of \citet{cotton2026inversion}.\footnote{An earlier version of this
technique used the original lattice method of \citet{cotton2021}. The 2026
methodology, which uses a shared field, is preferred.} It covers independent
performances and performances correlated through a factor, block, nested or tree
covariance.

\paragraph{The dependence tilt.}
The construction uses two laws, a \emph{reference} $S_0$ and a \emph{target} $S_1$.
Calibration to a benchmark $w^{\mathrm{target}}\in\operatorname{int}\Delta$ under
the reference inverts the population map,
$\theta^0 = W_{S_0}^{-1}(w^{\mathrm{target}})$ up to an additive constant
(\Cref{lem:calib}). The \emph{dependence tilt} re-runs the race under the target at
the same abilities,
\begin{equation}
  T_{S_0\to S_1}(w^{\mathrm{target}}) \;=\; W_{S_1}\!\big(W_{S_0}^{-1}(w^{\mathrm{target}})\big).
  \label{eq:tiltmap}
\end{equation}

In the Gaussian workhorse the two laws are two correlation matrices, a reference
$C_{\mathrm{calib}}$ and the estimated return correlation $C_{\mathrm{tilt}}$, and
the tilt is the portfolio's response to $C_{\mathrm{tilt}} - C_{\mathrm{calib}}$
(\Cref{rem:fixedpoint}). The target law may carry dependence, tail dependence
included, that the reference does not.

Almost everything below is a property of \eqref{eq:tiltmap}: index reproduction is
$T_{S_0\to S_0} = \mathrm{id}$ (\Cref{rem:fixedpoint}); the implied objective is
the Fenchel dual of $G_{S_1}$ (\Cref{thm:objective}); redundancy and tail
consistency are properties of $W_{S_1}$ at the fixed $\theta^0$
(\Cref{lem:redundancy,lem:tail}); and the tilt's smoothness is that of $W_{S_1}$
(\Cref{thm:smooth}). The Gaussian instance, in which $S_0, S_1$ are two correlation
matrices, is \Cref{alg:tilt} below. \Cref{fig:square} lays the composition out as a
square.

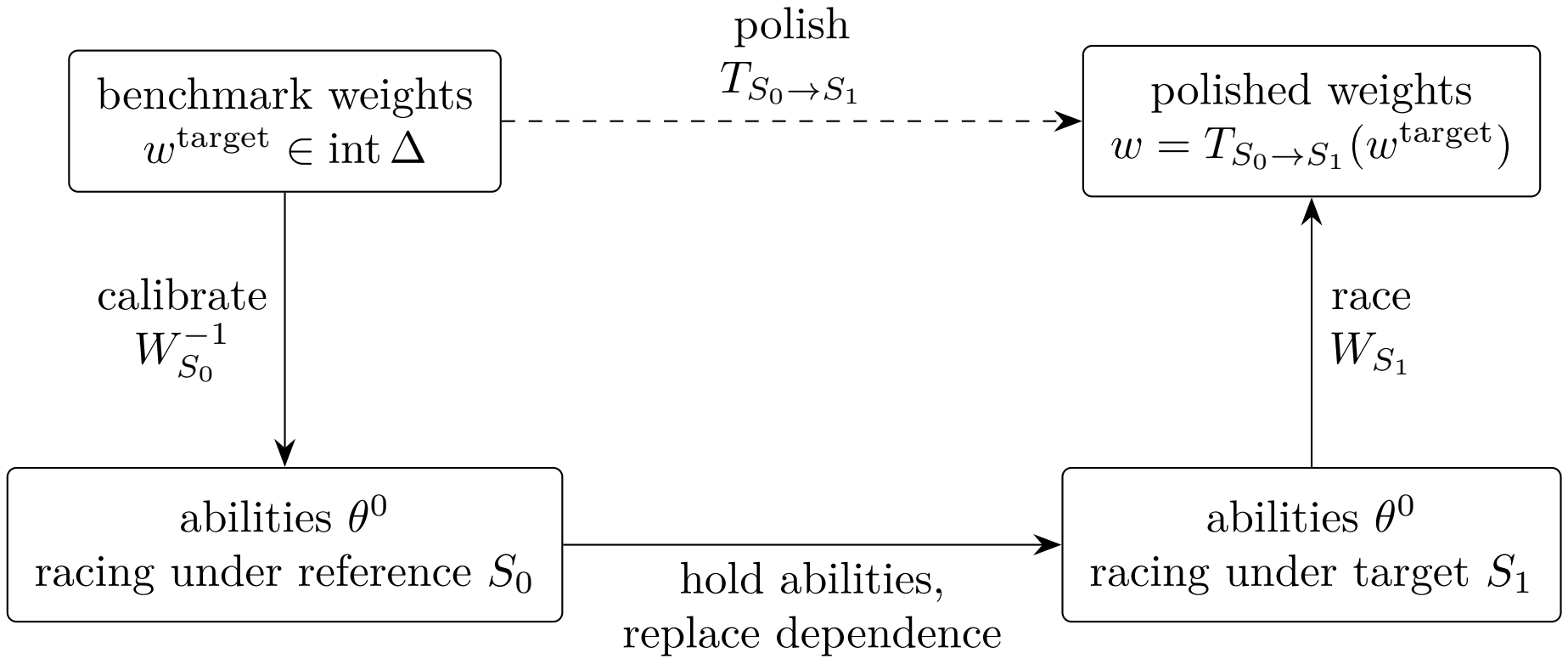
\begin{figure}[h]
  \centering
  \begin{tikzpicture}[
      font=\small,
      box/.style={draw, rounded corners=2pt, align=center, inner sep=6pt},
      >={Stealth[length=2.2mm]}]
    \node[box] (bw) at (0,0)
      {benchmark weights\\ $w^{\mathrm{target}}\in\operatorname{int}\Delta$};
    \node[box] (pw) at (8.0,0)
      {polished weights\\ $w = T_{S_0\to S_1}(w^{\mathrm{target}})$};
    \node[box] (a0) at (0,-3.3)
      {abilities $\theta^0$\\ racing under reference $S_0$};
    \node[box] (a1) at (8.0,-3.3)
      {abilities $\theta^0$\\ racing under target $S_1$};
    \draw[->, dashed] (bw) -- node[above, align=center]
      {polish\\ $T_{S_0\to S_1}$} (pw);
    \draw[->] (bw) -- node[left, align=center]
      {calibrate\\ $W_{S_0}^{-1}$} (a0);
    \draw[->] (a0) -- node[below, align=center]
      {hold abilities,\\ replace dependence} (a1);
    \draw[->] (a1) -- node[right, align=center]
      {race\\ $W_{S_1}$} (pw);
  \end{tikzpicture}
  \caption{The dependence tilt \eqref{eq:tiltmap}. The benchmark is calibrated to
  abilities under the reference law $S_0$, by the deterministic inverse. The
  abilities are held while the dependence is replaced by the target law $S_1$, and
  the race under $S_1$ returns the polished weights. The dashed arrow is the
  composite. When $S_1 = S_0$ the lower arrow changes nothing and the square
  returns the benchmark (\Cref{rem:fixedpoint}).}
  \label{fig:square}
\end{figure}

\begin{lemma}[Calibration]
\label{lem:calib}
For a Gaussian reference $S_0 = \mathcal N(0, C_0)$ with $C_0 \succ 0$, the map
$W_{C_0} : \R^n/\!\operatorname{span}\{\mathbf 1\} \to \operatorname{int}\Delta$ is a
smooth bijection with smooth inverse; equivalently, every strictly positive
benchmark $w^{\mathrm{target}}\in\operatorname{int}\Delta$ has a unique ability
vector $\theta^0$, modulo an additive constant, with
$W_{C_0}(\theta^0) = w^{\mathrm{target}}$.
\end{lemma}
\begin{proof}
$G_{C_0}$ is convex (\Cref{thm:objective}) and, for $C_0\succ0$, $C^\infty$ with
Hessian $\nabla^2 G_{C_0} = \nabla_\theta W_{C_0}$, the winning-probability
Jacobian, which is positive definite on the tangent space
$\{v:\mathbf 1^\top v = 0\}$ and annihilates $\mathbf 1$ (since
$G_{C_0}(\theta + c\mathbf 1) = G_{C_0}(\theta) + c$). Hence $G_{C_0}$ is strictly
convex on the quotient $\R^n/\!\operatorname{span}\{\mathbf 1\}$, so its gradient
$W_{C_0}$ is a diffeomorphism onto the relative interior of its range, which is
$\operatorname{int}\Delta$ as any coordinate can be driven to $0$ or $1$ by sending
abilities to $\mp\infty$.
\end{proof}
\noindent The benchmark must lie in the open simplex: a zero target weight sends its
strength $\theta_i$ to $-\infty$ (equivalently its ability $a_i$ to $+\infty$), so
zero-weight assets are dropped or floored before calibration.

\begin{algorithm}[h]
\caption{Dependence tilt (Thurstone portfolio)}
\label{alg:tilt}
\begin{algorithmic}[1]
\Require target weights $w^{\mathrm{target}}\in\Delta$; reference sampler
         $S_{\mathrm{calib}}$; target sampler $S_{\mathrm{tilt}}$ (Gaussian
         $\mathcal{N}(\,\cdot\,, C_{\mathrm{tilt}})$ by default).
\State $a \gets \textsc{Calibrate}(w^{\mathrm{target}}, S_{\mathrm{calib}})$
       \Comment{abilities s.t.\ the race under $S_{\mathrm{calib}}$ yields $w^{\mathrm{target}}$}
\State Draw $X^{(1)},\dots,X^{(M)} \sim S_{\mathrm{tilt}}(a)$ from \emph{fixed} seeds
       \Comment{Gaussian: $X^{(m)} = a + C_{\mathrm{tilt}}^{1/2} Z^{(m)}$}
\State $T^{(m)} \gets \argminop_k X^{(m)}_k$ (a set when tied), \quad
       $w_i \gets \dfrac{1}{M}\sum_{m=1}^{M}
       \dfrac{\mathbf{1}[\, i \in T^{(m)} \,]}{|T^{(m)}|}$
       \Comment{win frequency, ties split evenly}
\State \Return $w$
\end{algorithmic}
\end{algorithm}

The reference correlation $C_{\mathrm{calib}}$ may come from any family that can be
inverted deterministically (ibid.).
The simplest is the independent reference,
$C_{\mathrm{calib}} = I$.
A factor reference has one or a few factors common to all
assets.
The market reference is its one-factor case,
$C_{\mathrm{calib}} = \beta\beta^\top + \mathrm{diag}(1-\beta_i^2)$, with $\beta_i$
the correlation of asset $i$ with the benchmark-weighted portfolio.

A grouped
reference has a factor within each cluster of assets, such as a sector, and a
nested reference adds a common factor across the clusters.
A hierarchical
reference is a tree of shared effects, such as market, sector and industry.

Under the independent reference the tilt injects the whole of the estimated
correlation. Under a structured reference the benchmark is reproduced \emph{given}
that structure, and the tilt responds only to the residual correlation in
$C_{\mathrm{tilt}}$. The experiment of \Cref{sec:experiments} uses the one-factor
market reference, and the forecast-combination study of \Cref{sec:combination} the
independent one.

In the Gaussian workhorse a scalar $\phi \in [0,1]$ sets
$C_{\mathrm{tilt}} = (1-\phi)\,C_{\mathrm{calib}} + \phi\,\widehat{C}$. Then
$\phi = 0$ reproduces the benchmark (\Cref{rem:fixedpoint}) and $\phi = 1$ uses the
full estimate $\widehat{C}$.

The construction never inverts a covariance. It needs only a valid correlation for
sampling, repaired if necessary to the nearest correlation matrix, so the
\emph{target} race tolerates ill-conditioned or singular estimates (a singular
$C_{\mathrm{tilt}}$ merely makes the performances linearly dependent; duplicated
assets, with tie splitting, are one case). The \emph{reference} law is different: the calibration bijection
(\Cref{lem:calib}) requires a positive-definite $C_{\mathrm{calib}}$, and the smooth
sensitivity theory (\Cref{thm:smooth}) positive-definite target correlations; under
a singular reference one works with limits or selected subgradients. The construction's feasibility, fixed-point,
redundancy, monotonicity, and objective properties are established in \Cref{sec:properties}.

\section{Computation}
\label{sec:computation}

We mention only the numerical steps not already considered in
\citet{cotton2026inversion}.

\paragraph{Calibration (deterministic).}
The calibration step, the inverse map from target weights to abilities, is
computed deterministically (ibid.). A single survival field on a
lattice is shared across all assets, so one pass returns every winning
probability, with no Monte-Carlo error and cost linear in $n$.

For the one-factor reference the assets are conditionally independent given the
market factor, so the same race is evaluated at Gauss--Hermite nodes and
integrated over the factor.
The inverse is then a preconditioned fixed-point
iteration on this forward map, warm-started from the independent inverse and run
until the race reproduces the benchmark to $10^{-8}$; the loadings are clipped to
$|\beta_i| \le 0.99$.

A zero benchmark weight is floored at $10^{-12}$ before
calibration, and the floored name's ability is then a one-sided bound.
This is
the only place quadrature enters.

\paragraph{Tilt (Monte-Carlo).}
The target law is an arbitrary sampler, so the race under it is evaluated by
simulation. A Gaussian target whose covariance has the factor, block, nested or
tree form treated there also admits a deterministic forward race (ibid.), which we
do not use here.

The \texttt{allocation} package factors the race into a
\emph{draw} (the sampler) and a \emph{scoring} step, the argmin win-frequency
core, so the sampler is a plug-in: the Gaussian default recolours a fixed
standard-normal ensemble by $C_{\mathrm{tilt}}^{1/2}$ (a quasi-Monte-Carlo ensemble may be substituted to sharpen the win frequencies, and often their step-to-step differences, \Cref{sec:smoothness}); a Student-$t$ and a low-rank
factor race (for scale) ship alongside; and any user-supplied callable obeying the
fixed-seed contract supplies an arbitrary law. Tail consistency (\Cref{lem:tail}) follows by
driving the race with a downside-dependent sampler or, within the Gaussian
workhorse, a downside (lower-partial-moment) covariance.

\paragraph{Online updates and scale.}
At rebalancing the correlation estimate moves slowly, and \Cref{sec:smoothness}
shows the weights move smoothly with it. We exploit this by holding the
standard-normal seeds fixed and \emph{transporting} the path ensemble to the new
correlation (recolouring by the updated square root), so turnover tracks genuine
correlation change rather than sampling noise.

For large universes the dense correlation is never formed. A low-rank factor model $C = BB^\top + D$,
$D = \mathrm{diag}(\psi)$, draws $X^{(m)} = a + B Z_f^{(m)} + D^{1/2} Z_\epsilon^{(m)}$
from fixed $k$-dimensional factor seeds and $n$-dimensional idiosyncratic seeds,
so the transport and the argmin are streaming and cost $O(Mnk)$, scaling to
thousands of assets.

A factor basis is identified only up to rotation, and a
rotation between steps would re-colour the factor seeds and register as turnover.
The loadings are therefore taken from a randomized range finder with a fixed
projection, which holds the basis steady except at eigenvalue crossings and sign
flips; aligning each step's loadings to the last by a Procrustes rotation is the
general cure. The covariance estimate itself is supplied by any external online
estimator, so the method interoperates with standard covariance-forecasting
tooling.

\section{Comparison with covariance-based allocators}
\label{sec:comparison}

Minimum variance, hierarchical risk parity and their relatives are functions of a
covariance matrix. The race differs from them in two respects. It never inverts
the covariance, and it can respond to tail dependence.

\subsection{Avoiding matrix inversion}
\label{sec:robust}

The operational fragility of mean--variance optimization is the inversion of an
estimated covariance \citep{markowitz1952}: as $\Sigma$ nears singularity,
$\Sigma^{-1}$ and with it the weights explode.
The discipline's responses are
shrinkage toward a structured target \citep{ledoitwolf2004} and, more
radically, allocators that never form $\Sigma^{-1}$ at all (hierarchical risk
parity \citep{lopezdeprado2016}, risk parity \citep{maillard2010}), trading point
optimality for stability and scale.

The Thurstone race belongs to this inversion-free family: it
\emph{samples} from a correlation rather than inverting one, so it stays well posed
even when $\Sigma$ is singular or rank-deficient.

Covariance-based allocators also split a position between near-duplicates, but
unstably. Mean--variance settles the split by inverting $\Sigma$, and the direction
in which two assets become identical is exactly the direction in which $\Sigma$
loses rank; so the population answer is right while its sample estimate, dividing
through a vanishing eigenvalue, swings between the twins and flips sign with the
data \citep{markowitz1952}.

The clustering allocators, such as hierarchical risk parity
\citep{lopezdeprado2016}, and the Schur-complementary family
\citep{cotton2024schur} that relates these to the minimum variance portfolio,
de-duplicate by grouping instead, but discretely: the split jumps as cluster
membership flips. The race de-duplicates \emph{smoothly}, with a closed
characterization (\Cref{lem:redundancy}) and without ever forming $\Sigma^{-1}$.

Redundancy is near-singularity, so robustness to ill-conditioning, low turnover
(\Cref{thm:smooth}, \Cref{sec:experiments}) and the graceful split of redundant
exposure are one behaviour. The weights move smoothly along the direction in which
assets become collinear and a covariance inverse would explode.

Robustness to \emph{conditioning} is not robustness to \emph{tails}.
Every method
just named is a functional of the covariance, or of a correlation derived from it.
A covariance is a second moment; it summarises how assets move together on average
and says nothing about how they move together in the extreme.

Two universes with
identical covariance, hence identical minimum-variance, HRP, Schur, and
risk-parity weights, can carry entirely different probabilities of a simultaneous
crash.
The quantity that separates them, tail dependence, is not a moment, and no
re-estimation or shrinkage of $\Sigma$ recovers it.

\subsection{Empirical motivation}
\label{sec:tailmotiv}

That equity returns are more dependent in falling markets than a Gaussian model
allows is well documented.
\citet{longinsolnik2001} reject normality for the
joint lower tail of international equity returns but not for the upper tail, and
\citet{angchen2002} find that correlations between U.S. equity portfolios and
the market are higher in downturns than a normal distribution implies.
\citet{embrechts2002} set out why correlation is an incomplete summary of
dependence.

\citet{poon2004} distinguish asymptotic dependence from asymptotic
independence in the joint tails of stock indices and show that traditional
dependence measures can misstate portfolio risk, and \citet{patton2004} finds
economically significant gains from modelling asymmetric dependence in an
asset-allocation problem.
A standard summary is the lower-tail dependence
coefficient
\begin{equation}
  \lambda_L \;=\; \lim_{u\downarrow 0}\Prob\!\big(U_i < u \,\big|\, U_j < u\big)
  \label{eq:lambdaL}
\end{equation}
with $U_i = F_i(R_i)$ the probability-integral transform of asset $i$'s return,
which is zero for every Gaussian copula with correlation below one
\citep{sibuya1960}.

We add to this existing motivation a simple observation about the Dow 30. A
multivariate Gaussian fit to the daily returns of its constituents, pinning the
means and the full covariance, reproduces a shallow joint decline well enough, but
its joint tail thins far too fast. All of them closing down on the same day is only
mildly underpredicted; the gap widens sharply over the thresholds shown.

Over 2010--2024, days on which every name fell by more than two percent occurred
about eighty times more often than the fitted Gaussian allows, and beyond three
percent the Gaussian effectively never produces such a day, yet two did. The same
fit underpredicts joint \emph{crashes} far more than joint \emph{rallies}
(\Cref{tab:tail}).\footnote{Daily log returns of
the 28 Dow names with full 2010--2024 history (Yahoo Finance; some $3{,}770$ trading days; average pairwise
correlation $0.42$), against a Gaussian fit to their mean and covariance, the
probabilities by $10^{8}$ Monte-Carlo draws. The deepest rows rest on two to four
days, so the precise multiples are noisy; the monotone, asymmetric divergence is
not.}

\begin{table}[ht]
  \centering
  \caption{All $28$ Dow constituents moving by more than $q$ on the same day
  (2010--2024): empirical frequency, the frequency under a Gaussian fit to the
  mean and covariance, and their ratio. The Gaussian undercounts joint
  \emph{crashes} ever more steeply with depth, and far more than joint
  \emph{rallies}.}
  \label{tab:tail}
  \begin{tabular}{lccc@{\qquad}ccc}
    \toprule
    & \multicolumn{3}{c}{all down by ${>}q$} & \multicolumn{3}{c}{all up by ${>}q$} \\
    \cmidrule(lr){2-4}\cmidrule(lr){5-7}
    $q$ & emp. & Gaussian & ratio & emp. & Gaussian & ratio \\
    \midrule
    $1.0\%$ & $0.32\%$ & $0.080\%$  & $4\times$         & $0.24\%$ & $0.111\%$  & $2\times$  \\
    $1.5\%$ & $0.21\%$ & $0.012\%$  & $18\times$        & $0.13\%$ & $0.018\%$  & $7\times$  \\
    $2.0\%$ & $0.11\%$ & $0.0014\%$ & $77\times$        & $0.05\%$ & $0.0022\%$ & $25\times$ \\
    $3.0\%$ & $0.05\%$ & ${\sim}0$  & ${>}10^{4}\times$ & $0\%$    & ${\sim}0$  & n/a        \\
    \bottomrule
  \end{tabular}
\end{table}

The table changes the marginals and the copula together, so by itself it shows
only that the moment-matched Gaussian fails. Keeping each name's empirical marginal
and making only the copula Gaussian (normal-scores correlation, $10^8$ draws) does
worse still: all down by more than $2\%$ has probability $5\times10^{-6}$, against
$1.4\times10^{-5}$ for the full Gaussian fit and $0.11\%$ observed. The shortfall
lies in the dependence, not the marginals.

A race among assets reads the joint extreme directly. The winner of a race is an
\emph{order statistic} of the joint draw, and the law of an order statistic is set
by the tail copula, not by the covariance. Drive the race with a
simulation that carries lower-tail dependence and the weights respond. What governs
the response is the distribution of a cluster's worst performance relative to the
rest of the field, not the pairwise coefficient $\lambda_L$ alone
(\Cref{lem:tail}). An allocator that is a function of the
covariance alone cannot respond at all.

The race sees dependence only through relative performances, so a shock common to
every asset leaves the weights unchanged. A response requires that losses fall on
some names relative to others, as when a cluster crashes together and the rest of
the field does not.

\section{The race as a choice model}
\label{sec:choicemodel}

When the present methodology is applied to tilt capitalization-weighted indexes,
the contrast has an interesting parallel to old debates in psychometry and
preference. The race is Thurstone's model of choice. Capitalization weighting
corresponds to the rival model, Luce's, and the two differ in how weights respond
when the field of assets changes.

\subsection{Asset allocation as a choice}
\label{sec:choice}

The race of \Cref{sec:method} is the law of comparative judgment of
\citet{thurstone1927}, the canonical model of probabilistic choice. Each
alternative carries a latent ability and a noisy performance, and the one with the
extreme performance is chosen. On this reading the market selects among assets, and
a portfolio weight is the probability that an asset is chosen.

The tilt is informationally modest. It needs only the dependence, no return
forecast, and it \emph{anchors} to the benchmark, departing from the prevailing
allocation only as far as the correlation warrants.

\subsection{Luce's axiom and capitalization weighting}
\label{sec:luce}

The choice literature has a rival account, Luce's \citep{luce1959}, whose
multinomial form is the logit. Write $w_i(\mathcal U)$ for the weight a rule assigns to asset $i$ within a
universe $\mathcal U$. Capitalization weighting sets $w_i(\mathcal U) =
\mathrm{cap}_i / \sum_{j\in\mathcal U}\mathrm{cap}_j$, so the ratio
$w_i(\mathcal U)/w_j(\mathcal U) = \mathrm{cap}_i/\mathrm{cap}_j$ does not depend on
$\mathcal U$. That is Luce's choice axiom, independence of irrelevant
alternatives, and we call such a rule \emph{Lucian}.

Imagine you are a psychometrician trying to understand the market's choices, and
how they change when assets are removed. Luce's axiom is one hypothesis about that.
It would be reasonable to test a range of choice models against the market's
behaviour, not only Luce's. In a Thurstonian race the response to a removal depends
on how the removed asset co-moves with the rest (\Cref{lem:redundancy}).

The Thurstonian family is the older and the more general of the
two.\footnote{Luce's model is equivalent to a race with Gumbel performances
\citep{yellott1977}.} It lost the applied field to the logit on tractability:
beyond two alternatives its Gaussian member, the probit, has no closed form, and
recovering abilities from choice shares was considered prohibitive. The inversion
of \Cref{sec:method} removes that obstacle.

\subsection{Why the CAPM does not rescue naive indexing}
\label{sec:capm}

The passive industry defends capitalization weighting by appeal to the CAPM.
We
grant the CAPM in full.
The standard argument \citep{sharpe1964} is that every
investor is a mean--variance optimizer who agrees on the expected returns $\mu$ and
on the same covariance $\Sigma$, so each holds the risk-free asset together with the
same tangency portfolio, proportional to $\Sigma^{-1}(\mu - r\mathbf{1})$.

Market
clearing forces that portfolio to equal the supply, the capitalization-weighted
market, so $\mathrm{cap} \propto \Sigma^{-1}(\mu - r\mathbf{1})$ and the market
portfolio is efficient.\footnote{One wrinkle we do not dwell on:
investors have a well-established motivation to shrink the covariance
\citep{ledoitwolf2004}, and an aggregate of heterogeneous shrunk estimates
need not clear to a mean--variance-efficient market portfolio, so even the
equilibrium claim is not airtight.}

That endorsement is for the whole-market universe and does not transfer to the
restricted universes where weighting decisions are made. This is Roll's critique
\citep{roll1977}: the only testable content of the CAPM is the efficiency of
the \emph{true} market portfolio, and no proxy on a restricted universe inherits it
\citep{prono2009}. The block calculation below states the point in the present
notation. We do not claim it as new.

\begin{lemma}[Capitalization weighting under restriction]
\label{lem:restriction}
Suppose the CAPM holds on the full asset world $U$ with a non-diagonal $\Sigma$, so
that capitalization weighting is mean--variance efficient on $U$. On a strict
sub-universe $S \subsetneq U$ of at least two assets the capitalization-weighted portfolio is generically
inefficient, and the discrepancy is governed by the heterogeneity of the assets'
covariances with the excluded set $U \setminus S$.
\end{lemma}
\begin{proof}
Partition the market $U = S \cup X$ into the retained assets $S$ and the excluded
$X = U\setminus S$, with market weights $m = (m_S, m_X)$. CAPM equilibrium reads
$\mu - r\mathbf 1 = \gamma\,\Sigma_U\, m$ for some $\gamma > 0$; its $S$-block is
$\mu_S - r\mathbf 1 = \gamma(\Sigma_{SS} m_S + \Sigma_{SX} m_X)$, so the
restricted-universe tangency weights are
\begin{equation*}
  q_S \;\propto\; \Sigma_{SS}^{-1}(\mu_S - r\mathbf 1)
  \;=\; \gamma\big(m_S + \Sigma_{SS}^{-1}\Sigma_{SX}\, m_X\big),
\end{equation*}
while restricted capitalization weighting uses $m_S$. The two coincide iff
$\Sigma_{SS}^{-1}\Sigma_{SX}\, m_X = c\, m_S$ for some scalar $c > -1$, the sign
keeping the normalised weights on the simplex. At the full universe
$X = \varnothing$ and $c = 0$. On a strict sub-universe the condition is $|S|$
equations in the one unknown $c$, which fail for generic $\Sigma_{SX} \neq 0$.

The non-generic exceptions are a block-diagonal $\Sigma$ with $\Sigma_{SX} = 0$,
and an excluded set whose market portfolio regresses identically on every retained
asset, $\Sigma_{SX} m_X \propto \Sigma_{SS} m_S$. The wedge
$\Sigma_{SS}^{-1}\Sigma_{SX}\, m_X$, the coefficients from regressing the return of
the excluded portfolio $m_X$ on the retained assets' returns, is the part of each cap weight that reflects covariance
with $U\setminus S$, irrelevant to the $S$-frontier yet baked into the full-market
weight.
\end{proof}

Fundamental indexing reaches cap weighting's sub-optimality by a different route,
price inefficiency \citep{hsu2006}, while shrinkage \citep{ledoitwolf2004}
and tracking-error analysis \citep{roll1992} document the fragility of the
inputs.

\section{Theoretical properties}
\label{sec:properties}

This section establishes what the tilt guarantees: feasibility, benchmark
reproduction, how it treats redundant and tail-dependent assets, the objective
it implicitly optimizes, and how it relates to Markowitz.
Throughout this section the abilities $a$ are fixed and we view the
weights as the winning-probability map $w(C) := W_{\mathcal N(0,C)}(-a)$ of
\eqref{eq:popmap}.

\begin{remark}[Feasibility]
\label{rem:feasible}
For every positive-definite $C$ and every $a$, the weights lie in the
probability simplex: each realization contributes one unit of weight, divided
evenly among the assets attaining the minimum. (Even division, rather than a
random award among the tied, is also what keeps the estimator low-variance.)
\end{remark}
\noindent Long-only, fully invested portfolios therefore need no constraints,
penalties, or projection onto the simplex.

\begin{remark}[Index reproduction]
\label{rem:fixedpoint}
If the tilt correlation equals the calibration correlation,
$C_{\mathrm{tilt}} = C_{\mathrm{calib}}$, then $w = w^{\mathrm{target}}$, since the
abilities were calibrated to make exactly that race reproduce the target.
\end{remark}
\noindent The tilt is therefore a \emph{controlled perturbation} of the
benchmark: the deviation is driven by $C_{\mathrm{tilt}} - C_{\mathrm{calib}}$
and bounded by the Lipschitz estimate of \Cref{thm:smooth}.

\begin{lemma}[Redundancy consistency]
\label{lem:redundancy}
Replace asset $k$ by two perfect duplicates $k', k''$ (equal ability, unit
variance, mutual correlation $1$, and the same correlation as $k$ with every
other asset). Then, splitting ties evenly,
\begin{equation*}
  w_{k'} + w_{k''} = w_k^{\setminus}, \qquad
  w_{k'} = w_{k''} = \tfrac12 w_k^{\setminus}, \qquad
  w_j = w_j^{\setminus}\ \ (j \neq k', k''),
\end{equation*}
where $w^{\setminus}$ is the allocation in the original field containing the
single asset $k$.
\end{lemma}
\begin{proof}
Perfectly correlated unit-variance Gaussians with equal mean are almost surely
equal, $X_{k'} = X_{k''}$ a.s., so the field minimum, and hence every other
asset's winning event, is unchanged, while the pair ties exactly when $k$ would
have won. The even split halves that shared probability. This is a boundary case:
mutual correlation $1$ makes the correlation matrix singular, so the statement is
read in the positive-semidefinite limit. Along any approach with mutual
correlation $\uparrow 1$ the pair's combined weight converges to
$w_k^{\setminus}$, and the even split is the limit when the two copies are
exchangeable along the approach.
\end{proof}

At the independent extreme a duplicate is a \emph{fresh} draw, so the pair's
combined weight strictly exceeds $w_k^{\setminus}$ and draws share from every
other asset. As the duplicate's correlation rises from $0$ toward $1$
the pair's share moves \emph{continuously} (\Cref{thm:smooth}) from that
independent value, and at $1$ it reaches the redundancy-coherent
$w_k^{\setminus}$ by the limit above. \Cref{tab:redundancy} shows this for three equal-ability assets.

\begin{table}[h]
  \centering
  \caption{Redundancy consistency and diversification monotonicity. Three
  equal-ability assets; assets $1,2$ are duplicates with mutual correlation
  $\rho_{12}$, asset $0$ independent of them ($M = 4\times10^5$). The duplicated
  pair's share falls monotonically from the independent $2/3$ to the
  redundancy-coherent $1/2$.}
  \label{tab:redundancy}
  \begin{tabular}{ccc}
    \toprule
    $\rho_{12}$ & $w_0$ & $w_1 + w_2$ \\
    \midrule
    $0.00$ & $0.333$ & $0.667$ \\
    $0.50$ & $0.384$ & $0.616$ \\
    $0.90$ & $0.449$ & $0.551$ \\
    $0.99$ & $0.484$ & $0.516$ \\
    $1.00$ & $0.500$ & $0.500$ \\
    \bottomrule
  \end{tabular}
\end{table}

The monotone descent in \Cref{tab:redundancy} holds more generally.

\begin{proposition}[Diversification monotonicity]
\label{prop:monotone}
In a Gaussian race, raise any of the covariances between members of a group $T$,
holding fixed the variances, the abilities and every other covariance. Then the
weight of every asset outside $T$ weakly increases, and the group's combined weight
$\sum_{i\in T} w_i$ weakly decreases. The members of $T$ need not have equal
abilities, and the assets outside may be correlated with the group.
\end{proposition}
\begin{proof}
Fix $j \notin T$. Asset $j$ wins when $D_i = X_i - X_j > 0$ for every $i \neq j$.
The vector $D$ is Gaussian with
$\operatorname{Cov}(D_i, D_k) = \operatorname{Cov}(X_i, X_k)
- \operatorname{Cov}(X_i, X_j) - \operatorname{Cov}(X_k, X_j)
+ \operatorname{Var}(X_j)$. Raising $\operatorname{Cov}(X_i, X_k)$ for
$i, k \in T$ raises the corresponding entries and leaves the means, the variances
and the other entries unchanged.

By Slepian's inequality \citep{slepian1962} the orthant probability
$\Prob(D_i > 0\ \forall i)$ is non-decreasing in the off-diagonal covariances at
fixed means and variances. So $w_j$ weakly increases for each $j \notin T$, and the
group's combined weight, one minus their sum, weakly decreases. For an
equal-ability group independent of the field with common correlation $\rho$, the
combined weight falls from its independent value at $\rho = 0$ to a single asset's
weight at $\rho = 1$ (\Cref{lem:redundancy} is the case $|T| = 2$, $\rho = 1$).
\end{proof}

\noindent This is the diversification content of the tilt: correlated clusters
are progressively de-weighted as their internal correlation rises, with no
explicit risk term. The result allows unequal abilities and outsiders correlated
with the group. It does not cover correlation changes that also touch the group's
dependence with the complement, or non-Gaussian laws.

\subsection{Tail consistency}
\label{sec:tail}

We fix the sign convention for this section.
The race uses
minimum-performance-wins and its winner is an extreme order statistic, so it
reads one tail of the shocks, the lower one.
The shocks are therefore
\emph{return-signed}: a crash is $\varepsilon_i \to -\infty$, and a cluster that
crashes together is one whose centred performances are small together.

The
winner is then the worst performer.
Pointing the order statistic at the crash tail
lets the race read the crash copula.
In the maximum form \eqref{eq:popmap} the same
convention makes $\eta = -\varepsilon$ a loss and joint crashes its upper tail.

\Cref{prop:monotone} de-weights a cluster by its \emph{full} correlation.
Yet two
clusters with an identical covariance can behave oppositely in the tail: one may
crash together while the other merely co-moves on average.
A symmetric second
moment cannot tell them apart.

If instead the race is driven by the assets'
\emph{downside} dependence, either approximately through their co-lower-partial-moments
(still a second moment) or exactly through a tail-dependent joint law for the
performances, the de-weighting of \Cref{prop:monotone} keys to genuine tail
co-movement rather than to average correlation.
We call this \emph{tail consistency}.

\begin{lemma}[Tail consistency]
\label{lem:tail}
Let $G$ be a subgroup of equal-ability assets, write
$M_G = \min_{i\in G} X_i$ and $Y = \min_{j\notin G} X_j$ with $Y$ independent of
$G$ and $\Prob(M_G = Y) = 0$, so the subgroup's combined weight is
$w_G = \Prob(M_G < Y)$. Then:
\begin{enumerate}
\item[\textup{(i)}] If a change in the subgroup's joint law raises $M_G$ in
  first-order stochastic order while fixing $Y$, then $w_G$ does not increase.
\item[\textup{(ii)}] In the comonotone limit $X_i = Z_G$ for all $i\in G$,
  $M_G = Z_G$, so $w_G$ equals the winning probability of a single competitor with
  performance $Z_G$, independent of $|G|$, and exchangeability splits it equally,
  each member receiving $w_G/|G|$.
\end{enumerate}
\end{lemma}
\begin{proof}
For (i), $w_G = \Prob(M_G < Y) = \E[\overline F_Y(M_G)]$ with $\overline F_Y$ the
survival function of $Y$, which is non-increasing; a first-order stochastic
increase in $M_G$ therefore cannot increase $\E[\overline F_Y(M_G)]$. For (ii),
comonotonicity gives $M_G = Z_G$, so $\{\text{winner}\in G\} = \{Z_G = \min_k X_k\}$,
the winning event of a single competitor; this does not depend on $|G|$, and
exchangeability within $G$ splits it equally.
\end{proof}

\Cref{lem:tail} is the tail analogue of \Cref{prop:monotone}. The race responds to
not the pairwise tail-dependence coefficient $\lambda_L$, which does not order
copulas, but the whole \emph{distribution of the group minimum} $M_G$, whose lower
tail is fixed by the joint lower-tail copula.

As that lower-tail co-movement deepens, with $M_G$ rising stochastically while the
marginals and even the full correlation are held fixed, the subgroup's combined
weight falls from the head-count value toward the single-competitor value, so its
\emph{tail-effective} cardinality runs from $|G|$ to $1$. For one independent asset
racing a symmetric cluster of the same ability that limit is $\tfrac12$ regardless
of $|G|$.

\begin{figure}[h]
  \centering
  \includegraphics[width=0.80\textwidth]{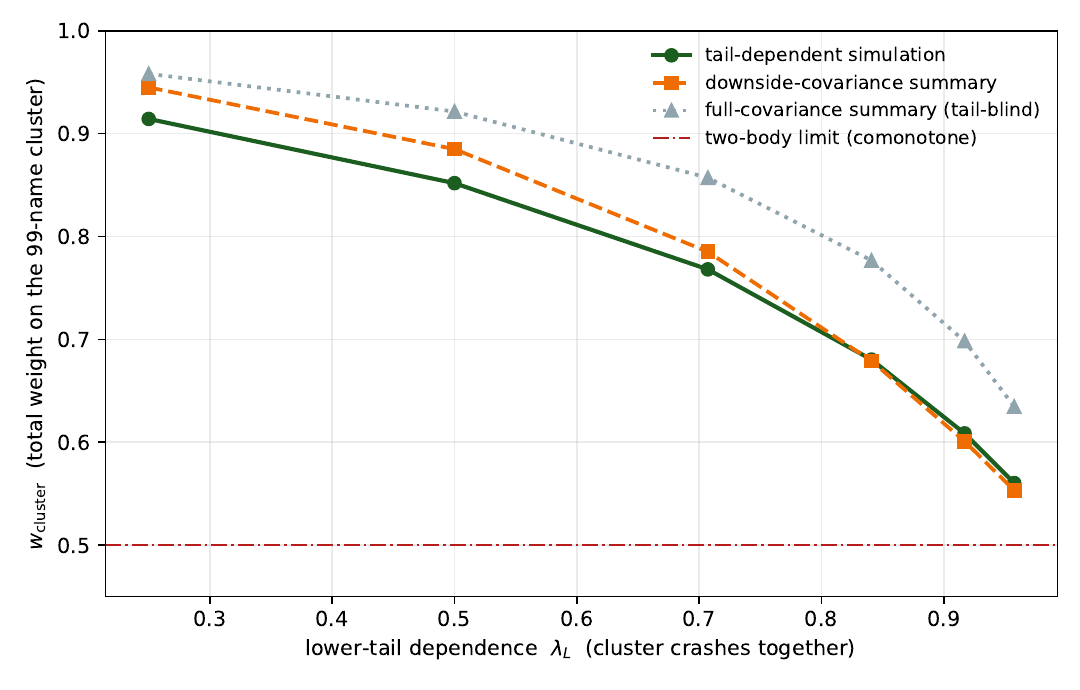}
  \caption{Tail consistency. One independent asset versus a $99$-name cluster
  with Clayton lower-tail dependence $\lambda_L$ (assets crash together, rally
  independently; standard-normal margins; $M=1.5\times10^5$; minimum-wins race on
  centred return-signed performances, so the worst performer wins). As $\lambda_L\to1$ \emph{within this Clayton family} the
  cluster's combined weight falls toward the two-body limit $\tfrac12$
  (\Cref{lem:tail} gives the comonotone endpoint; the monotone descent is
  family-specific), and the $99$ names de-duplicate to a single horse. Driving the race by the downside semicovariance
  (lower partial co-moments) recovers almost all of the effect; the full
  covariance is tail-blind and stays far above. The small residual gap between the
  downside-covariance summary and the true tail copula is the part of the
  dependence that is not a second moment at all.}
  \label{fig:tail}
\end{figure}

The \emph{effective number of bets is state-dependent}: in calm states $|G|$ names
may be $|G|$ partial bets, while in a crash they are one. A covariance averages
across states and cannot represent that collapse; an order-statistic race can,
because the winning event is itself a tail event. Whether a given parametric
family deepens $M_G$ monotonically is a family-specific question. For the Clayton
family of \Cref{fig:tail} it does: the family increases in the supermodular order
with its parameter \citep{weihu2002, mullerscarsini2005}, so the group minimum
rises in stochastic order.

The response is to the law of $M_G$ and not to tail asymmetry as such. For an
exchangeable pair racing an independent outsider, all three with the same
continuous performance marginal, exchanging lower-tail for upper-tail dependence
(the pair's copula for its survival copula) leaves the weights unchanged.

\begin{remark}[Two layers of tail dependence]
\label{rem:twolayers}
Full covariance is blind to the downside asymmetry (\Cref{fig:tail}, grey); the
downside semicovariance captures the asymmetry but is still a second moment,
dominated by moderate losses; the exact object is the law of
$M_G = \min_{i\in G} X_i$, set by the lower-tail copula, which the argmin reads
directly from a tail-dependent simulation and which no covariance summary
represents.

A Gaussian race driven by the downside semicovariance moves because that matrix
differs from the full correlation when the law is asymmetric, not because the
Gaussian sampler carries any tail asymmetry of its own. In the race of
\Cref{fig:tail} the second-moment shadow is a close approximation (orange versus
green), so a downside-covariance estimator suffices in practice, with the
simulation path as the exact limit.
\end{remark}

\begin{remark}[Centring]
\label{rem:centring}
The race must run on \emph{centred} performances. With non-zero means the extreme
order statistic tracks the lowest-drift asset and swamps the tail-dependence
signal; in the tilt the abilities carry the location and the race acts on the
centred residual.
\end{remark}

\subsection{The implied objective}
\label{sec:objective}

The tilt is defined procedurally, by winning probabilities. It is natural to ask
what objective, if any, it optimizes.

Specializing the population map \eqref{eq:popmap} to the Gaussian race, the
\emph{expected-best} potential is
\begin{equation}
  G_C(\theta) = \E\Big[\max_i\,(\theta_i + \eta_i)\Big], \qquad
  \eta \sim \mathcal{N}(0, C),
  \label{eq:surplus}
\end{equation}
with $\theta = -a$ (so a larger $\theta$ denotes a stronger competitor).

\begin{theorem}[Implied objective]
\label{thm:objective}
For $C \succ 0$, $G_C$ is convex and $C^\infty$ in $\theta$, the weights are its gradient,
$w = \nabla G_C(\theta)$, and equivalently $w$ is the unique solution of the
regularized program
\begin{equation}
  w \;=\; \argmaxop_{p \in \Delta}\ \big\{\, \langle \theta, p \rangle
  - \Omega_C(p) \,\big\},
  \label{eq:regularized}
\end{equation}
where $\Omega_C = G_C^{*}$ is a convex regularizer (the Fenchel conjugate of
$G_C$) supported on the simplex $\Delta$.
\end{theorem}
\begin{proof}
$G_C$ is an expectation of maxima of functions affine in $\theta$, hence convex; with an
almost-surely unique maximizer the envelope theorem gives
$\partial G_C/\partial\theta_i = \Prob(i = \argmaxop_k(\theta_k + \eta_k)) = w_i$,
i.e.\ $w = \nabla G_C$ (the Williams--Daly--Zachary identity
\citep{williams1977, mcfadden1981}). Equation~\eqref{eq:regularized} is the
Fenchel--Young duality for the convex $G_C$ \citep{blondel2020}; softmax and
sparsemax are the special cases where $\Omega$ is negative Shannon entropy,
$\sum_i p_i\log p_i$, or half the squared Euclidean norm \citep{martins2016}.
\end{proof}

So the portfolio maximizes an ability-weighted exposure $\langle\theta,p\rangle$
minus a convex \emph{diversification penalty} $\Omega_C$ that is determined by the
correlation. It is a mean--(convex-risk) allocator whose feasible set is the
simplex, which is why the solution is long-only and fully invested. This is the
random-utility ``social-surplus'' / perturbed-optimizer construction
\citep{mcfadden1981, williams1977, berthet2020, papandreou2011}.

The perturbation law indexes a whole \emph{family of dependence-aware entropies}:
$\Omega_S(p)$ is the cost of concentrating choice probability on $p$ under
dependence $S$, the information cost of a rationally inattentive chooser whose logit
foundation is the Gumbel case \citep{matejka2015, fosgerau2020}.

Gumbel noise yields $\Omega = $ negative Shannon entropy and $w = $ softmax, a
\emph{correlation-blind} (Lucian) allocator, the Gumbel-max representation of the softmax in
the machine-learning literature \citep{jang2017, maddison2017}; Gaussian noise with
covariance $C$ makes $\Omega_C$ \emph{correlation-aware}, which produces the
redundancy consistency of \Cref{lem:redundancy}; a tail-dependent law makes it
\emph{tail-aware} (\Cref{lem:tail}). Spreading across independent names is rewarded
and spreading across comonotone names is not.

Since $w = \nabla G_C(\theta)$ is the gradient of a convex potential, it is smooth
($G_C$ is a smoothing of the max in the sense of \citet{nesterov2005}),
consistent with \Cref{thm:smooth}. For general $C$ the regularizer $\Omega_C$ has no
closed form, unlike the entropy/softmax special case, but it exists and is convex,
which is all we use.

\subsection{Temperature and selection by strength}
\label{sec:temperature}

The program \eqref{eq:regularized} carries a free temperature.
Scaling
the strengths by an inverse temperature $\beta > 0$,
\begin{equation}
  w^{\beta} = \nabla G_C(\beta\theta)
  = \argmaxop_{p\in\Delta}\Big\{\langle\theta, p\rangle - \tfrac{1}{\beta}\,\Omega_C(p)\Big\},
  \label{eq:temperature}
\end{equation}
reweights the diversification penalty against the linear reward: $\beta = 1$ is
the calibrated tilt, and larger $\beta$ sharpens selection by strength.

That is not
the same as monotone concentration in the usual portfolio sense.
With
$C$ having $\rho_{12}=0.99$ and asset~3 independent, and $\theta=(0.1,0.1,0)$, the
weights are $(0.272, 0.272, 0.456)$ at $\beta=1$, exactly equal at
$\beta\approx5.52$, and $(0.386, 0.386, 0.227)$ at $\beta=10$, tending to
$(\tfrac12,\tfrac12,0)$: raising $\beta$ from $1$ first makes the allocation more
even before it concentrates on the stronger pair.

\begin{lemma}[Selection by strength, redundancy preserved]
\label{lem:temperature}
For every $\beta > 0$ the map $w^{\beta} = \nabla G_C(\beta\theta)$ is a simplex
allocation, and
\begin{enumerate}
\item[\textup{(i)}] it preserves redundancy and tail consistency: equal-strength
  comonotone duplicates split evenly at every $\beta$
  (\Cref{lem:redundancy,lem:tail});
\item[\textup{(ii)}] a strictly sub-maximal competitor ($\theta_i < \max_j\theta_j$)
  has $w^{\beta}_i \to 0$ as $\beta\to\infty$, the race tending to a hard
  $\argmaxop$ on strength;
\item[\textup{(iii)}] as $\beta\to 0$, $w^{\beta}\to\nabla G_C(0)$, the winning
  probabilities of the dependence law alone, the strengths washed out.
\end{enumerate}
\end{lemma}
\begin{proof}
Scaling all strengths by $\beta$ leaves equal strengths equal and comonotone
performances comonotone, so the tie arguments of
\Cref{lem:redundancy,lem:tail} are untouched, giving~(i). For~(ii), with
$j^\star = \argmaxop_j \theta_j$, $w^{\beta}_i \le
\Prob\big(\eta_i - \eta_{j^\star} > \beta(\theta_{j^\star} - \theta_i)\big) \to 0$
since $\theta_{j^\star} - \theta_i > 0$. For~(iii), $G_C$ is $C^1$, so
$\nabla G_C(\beta\theta) \to \nabla G_C(0)$ as $\beta\to 0$.
\end{proof}

Temperature addresses the construction's one residual cost.
When a cluster
de-duplicates, the freed weight is shared with the rest of the field, including weak
competitors; by \Cref{lem:temperature}(ii) that leak to sub-maximal names falls to
zero as $\beta$ grows, while the even split among the duplicates is left intact
by~(i).

Sensitivity to the
\emph{correlation} does not worsen with $\beta$: the bound of \Cref{thm:smooth}
is uniform in the strengths, hence in $\beta$, and with a unique strongest
competitor a large $\beta$ makes the weights nearly insensitive to dependence.
Sensitivity to the \emph{strengths} does grow with $\beta$, sharply so near tied
strengths, as the map approaches a hard $\argmaxop$.
The calibrated $\beta = 1$
reproduces the benchmark.

\subsection{Any simulation, and the implied penalty}
\label{rem:anysim}

Nothing in \Cref{thm:objective} uses Gaussianity.
For any centred performance law
$S$ set $G_S(\theta) = \E[\max_i(\theta_i + \eta_i)]$ with $\eta = -\varepsilon$,
$\varepsilon \sim S$, as in \eqref{eq:popmap}.

This is convex
in $\theta$ for any $S$, so the tie-split winning vector is a selected subgradient,
$w \in \partial G_S(\theta) = \argmaxop_{p\in\Delta}\{\langle\theta, p\rangle -
\Omega_S(p)\}$ with $\Omega_S = G_S^{*}$ convex on the simplex; when $S$ is full-rank
continuous this subgradient is the unique gradient $w = \nabla G_S(\theta)$.
The
weights always solve a
mean--(convex regularizer) program; the simulation enters only through the penalty
$\Omega_S$, which carries its full dependence, tails included.

The regularity of the gradient identity depends on the law, in three regimes.
(i) A full-rank \emph{continuous} $S$ makes $G_S$ differentiable with an
almost-surely unique maximizer, so $w = \nabla G_S(\theta)$ and the program has a
unique solution.

(ii) A \emph{singular or tie-prone} $S$ (atoms, deterministic ties, duplicated
coordinates) leaves $G_S$ convex but possibly non-differentiable; the tie-split
weights are then a selected subgradient $w\in\partial G_S(\theta)$, and uniqueness
or smoothness may fail. This is the regime of the exact duplicate in
\Cref{lem:redundancy}.

(iii) A \emph{finite Monte-Carlo} $S$ gives a piecewise-linear empirical $G_{S,M}$
whose weights are step functions of the parameters.

\Cref{lem:redundancy,lem:tail} carry over to regimes~(ii) and~(iii) only where
the duplicated pair, or the group, ties the rest of the field with probability
zero. If an outsider can tie them, even splitting gives the pair two shares of
the tie where the single asset had one, and the other weights change.
Differentiability and the unique optimizer belong to regime~(i).

In this sense the portfolio is optimal for an arbitrary simulation, though
$\Omega_S$ is not in general a \emph{named} risk measure: the Gumbel case
(negative Shannon entropy, softmax) is closed-form, and in general $\Omega_S$,
the Gaussian $\Omega_C$ for general $C$ included, is implicit. Tail consistency
(\Cref{lem:tail}) says that $\Omega_S$ charges for tail
co-movement when $S$ carries it.

As the social-surplus conjugate, $\Omega_S$ is a \emph{generalized entropy}: it
rewards spreading across \emph{independent} options but counts only the
dependence-effective number of bets, so it will not reward spreading across
comonotone names (\Cref{lem:redundancy,lem:tail}).
For the Gaussian race, or any
law whose winning-probability Jacobian is nondegenerate on the simplex tangent
space, it is locally quadratic, its Hessian the \emph{inverse} of that Jacobian
(\Cref{sec:markowitz}), hence a Mahalanobis penalty in the choice geometry.

This
does not extend to every continuous full-rank law.
Independent noises
$\eta_1\sim\tfrac12\,\mathrm{U}[-3,-2]+\tfrac12\,\mathrm{U}[2,3]$ and
$\eta_2\sim\mathrm{U}[-0.1,0.1]$ give $w=(\tfrac12,\tfrac12)$ whenever
$|\theta_1-\theta_2|<1.9$, so the Jacobian vanishes on an open set and has no
inverse.

$\Omega_S$ is not a coherent risk measure (neither variance nor CVaR), but the
canonical Fenchel--Young regularizer of the perturbed argmax
\citep{berthet2020}.

\subsection{Markowitz and the Thurstone inverse}
\label{sec:markowitz}

The implied objective of \Cref{thm:objective} is a reverse-optimization analogue
of Markowitz. The comparison separates three roles: the benchmark, the return or ability vector that
rationalises it, and the risk or diversification geometry used to perturb it.

\paragraph{The Markowitz inverse.}
The long-only mean--variance problem
\[
  w^M = \argmaxop_{p\in\Delta}\big\{\mu^\top p - \tfrac{\gamma}{2}p^\top\Sigma p\big\}
\]
has first-order condition $\mu - \gamma\Sigma w^M - \lambda\mathbf 1 = 0$, that is
\[
  w^M = \gamma^{-1}\Sigma^{-1}(\mu - \lambda\mathbf 1)
\]
when no inequality binds. Expected returns are mapped to weights by the \emph{inverse}
covariance, and that inverse is the source of the method's fragility: a small
eigenvalue of $\Sigma$ becomes a large eigenvalue of $\Sigma^{-1}$, so a small
return component in a near-null direction can produce a large, unstable position.

\paragraph{Reverse optimization.}
Reverse (Black--Litterman / Grinold) optimization turns this around.
If a benchmark
$w^0$ is optimal under a reference covariance $\Sigma_0$, it \emph{implies} the
return vector $\mu = \gamma\Sigma_0 w^0 + \lambda\mathbf 1$: the reverse problem
applies the covariance itself, not its inverse, inferring the linear reward that
would have made $w^0$ optimal under the reference geometry.

Perturbing the
covariance to $\Sigma_\phi = \Sigma_0 + \phi\,\Delta\Sigma$ while holding $\mu$
fixed, and dropping constants and simplex-linear terms, gives the
\emph{benchmark-centered} program
\[
  w^M_\phi = \argminop_{p\in\Delta}\Big\{\tfrac{\gamma}{2}(p-w^0)^\top\Sigma_0(p-w^0)
  + \tfrac{\gamma\phi}{2}\,p^\top\Delta\Sigma\,p\Big\}.
\]
A covariance change poses no new optimization; it perturbs the benchmark.
At
$\phi=0$ the solution is $w^0$, and for small $\phi$ it departs only as the added
penalty forces.

\paragraph{The Thurstone analogue.}
The tilt has the same structure, with the quadratic Markowitz geometry replaced by
the Fenchel geometry of the race.
Calibration finds $\theta$ with
$w^0 = \nabla G_{S_0}(\theta)$, equivalently $\theta = \nabla\Omega_{S_0}(w^0)$ on
the simplex tangent space (up to the additive constant in $\theta$), the analogue
of $\mu = \gamma\Sigma_0 w^0 + \lambda\mathbf 1$.

Holding the score $\theta$ fixed
and tilting the law to $S_\phi$,
\[
  w^T_\phi = \argmaxop_{p\in\Delta}\{\theta^\top p - \Omega_{S_\phi}(p)\}
  = \argminop_{p\in\Delta}\{\Omega_{S_\phi}(p) - \nabla\Omega_{S_0}(w^0)^\top p\}.
\]
Adding and subtracting $\Omega_{S_0}(p)$ writes this as
\[
  w^T_\phi = \argminop_{p\in\Delta}\big\{ D_{\Omega_{S_0}}(p, w^0)
  + [\Omega_{S_\phi}(p) - \Omega_{S_0}(p)] \big\},
\]
with $D_{\Omega_{S_0}}(p,w^0) = \Omega_{S_0}(p) - \Omega_{S_0}(w^0)
- \nabla\Omega_{S_0}(w^0)^\top(p-w^0)$ the Bregman divergence of the reference
regularizer.

Since $G_{S_0}(\theta + c\mathbf 1) = G_{S_0}(\theta) + c$, the domain
of $\Omega_{S_0}$ is the simplex and $\nabla\Omega_{S_0}(w^0)$ is its gradient on
the tangent space $\{v : \mathbf 1^\top v = 0\}$; the additive constant in
$\theta$ drops out of $\nabla\Omega_{S_0}(w^0)^\top(p - w^0)$ because
$\mathbf 1^\top(p - w^0) = 0$.

For a smooth perturbation $\Omega_{S_\phi} = \Omega_{S_0}
+ \phi\,\dot\Omega_{\Delta S} + O(\phi^2)$, so
\[
  w^T_\phi \approx \argminop_{p\in\Delta}\big\{ D_{\Omega_{S_0}}(p, w^0)
  + \phi\,\dot\Omega_{\Delta S}(p) \big\},
\]
the exact analogue of the reverse-Markowitz perturbation under the correspondence
\[
  \tfrac{\gamma}{2}(p-w^0)^\top\Sigma_0(p-w^0) \leftrightarrow D_{\Omega_{S_0}}(p,w^0),
  \qquad
  \tfrac{\gamma}{2}p^\top\Delta\Sigma\,p \leftrightarrow \dot\Omega_{\Delta S}(p).
\]

Markowitz measures displacement from the benchmark by a quadratic form in
$\Sigma_0$; the tilt measures it by the Bregman divergence of the reference race.

\paragraph{Relation to Black--Litterman.}
The construction is loosely analogous to Black--Litterman \citep{black1992},
and could be used in conjunction with it.
Calibration backs the abilities out of a
benchmark, as Black--Litterman backs equilibrium-implied returns out of the market
portfolio, and the tilt then expresses a view, here on how the assets
\emph{co-move} rather than on what they return, with $\phi$ its confidence
($\phi = 0$ reproduces the benchmark, $\phi = 1$ is full conviction).

A view such as
``these names crash together more than the benchmark assumes'' is a statement
about dependence, including tail dependence, and enters through the target law.
The two can be combined: a Black--Litterman posterior portfolio, carrying the
return views, can serve as the benchmark the tilt anchors to.

The reverse step is nonlinear here. Black--Litterman's implied returns come from a linear first-order
condition ($\mu = \gamma\Sigma_0 w^0$, no inverse), whereas the choice geometry
requires the gradient inverse $(\nabla G_{S_0})^{-1}$, which the
inversion of \citet{cotton2026inversion} supplies deterministically and in
linear time.
Only the simple \emph{reference} law is inverted; the correlation- or
tail-dependent target enters by forward sampling.

The closest existing device is
Meucci's entropy pooling \citep{meucci2008}, which tilts a scenario
\emph{distribution} to satisfy flexible views (tails included) and then
re-optimizes.
The race instead tilts the weight vector \emph{directly} on the
simplex, without a second optimization.

\paragraph{The displaced inverse.}
Locally the two are closer.
For $p = w^0 + \delta$,
$D_{\Omega_{S_0}}(w^0+\delta, w^0) = \tfrac12\delta^\top H_0\delta + O(\|\delta\|^3)$
with $H_0 = \nabla^2\Omega_{S_0}(w^0)$.
Convex duality gives
$H_0 = [\nabla^2 G_{S_0}(\theta)]^{-1} = [\nabla_\theta w(\theta)]^{-1}$, the inverse
of the winning-probability Jacobian.
Here and below the Jacobian is taken on the
simplex tangent space $\{v:\mathbf 1^\top v=0\}$, where it is positive definite, the
constant direction $\mathbf 1$ being its kernel (a Moore--Penrose inverse modulo
$\mathbf 1$).

The local penalty is
$\tfrac12\delta^\top[\nabla_\theta w(\theta)]^{-1}\delta$: a Markowitz-like
quadratic with the \emph{inverse choice-sensitivity} in place of $\Sigma$.
The
Markowitz inverse is not replicated but \emph{displaced}, from return space to
choice space: $\Sigma^{-1}$ maps returns to weights, whereas
$[\nabla_\theta w(\theta)]^{-1}$ maps weight displacements to ability costs.
The inversion of \citet{cotton2026inversion} is the global form of this
inverse, from desired winning
probabilities to abilities under the reference race.

The construction is therefore
inversion-free in the \emph{asset} covariance (it samples from the dependence law
and never forms $\Sigma^{-1}$), yet convex duality still leaves an inverse, now a
bounded, simplex-supported curvature rather than a lever on small covariance
eigenmodes.
Singular dependence merely means the performances are linearly dependent,
duplicated assets being one case, not that the optimizer takes explosive
offsetting positions.

In a sweep driving the reference correlation
toward singularity (condition number into the hundreds) the choice-sensitivity
$\nabla_\theta w$ stayed uniformly scaled, its own condition number near one, and a
Newton calibration step preconditioned by it converged in a handful of iterations.
This is an observation, not a theorem.
Like the softmax Jacobian, $\nabla_\theta w$ degenerates as a weight $w_i \to 0$, so
benchmarks with very small (or floored) weights can degrade the local inverse
geometry near the simplex boundary even when the dependence is well conditioned.

\paragraph{A selection identity.}
For the Gaussian workhorse one identity sits behind this local geometry.
\begin{lemma}[Selection identity]
\label{lem:tweedie}
With $X = \theta + \eta$, $\eta\sim\mathcal N(0,C)$ for $C\succ0$, and
$I = \argmaxop_k X_k$, the winning probability $w_i(\theta) = \Prob_\theta(I=i)$
satisfies the selection form of Tweedie's formula \citep{efron2011}
\begin{equation*}
  \E[X \mid I=i] = \theta + C\,\nabla_\theta\log w_i(\theta), \qquad
  \frac{\partial w_i}{\partial\theta_j}
  = w_i(\theta)\,\big[C^{-1}(\E[X\mid I=i] - \theta)\big]_j.
\end{equation*}
(For singular $C$ the identity holds with the pseudoinverse for directional
derivatives in $\operatorname{range}(C)$, where ties have probability zero; along
$\ker C$ a perturbation can break an exact tie deterministically and $w$ jumps.)
\end{lemma}
Both lines are the score identity. Differentiating
$w_i(\theta) = \int_{A_i} \varphi_C(x - \theta)\,dx$, where
$A_i = \{x : x_i = \max_k x_k\}$, under the integral sign gives
\[
  \nabla_\theta w_i = \int_{A_i}
  C^{-1}(x - \theta)\,\varphi_C(x - \theta)\,dx
  = w_i\, C^{-1}\big(\E[X \mid I = i] - \theta\big).
\]
The score of the winning probability is the conditional displacement of the latent
performance given that $i$ won; the Jacobian $\nabla_\theta w(\theta)$, whose
inverse is the local penalty curvature, is a matrix of selection sensitivities.
Tweedie's identity, the Markowitz analogy, and the Fenchel dual all describe the
local geometry of the winning-probability map.

\paragraph{Summary.}
Markowitz is expected return minus a quadratic covariance penalty; reverse
Markowitz reads the benchmark as an implied return perturbed by a covariance
change; the tilt is benchmark-implied ability minus a race-induced convex penalty;
and locally that penalty is Markowitz's, with $[\nabla_\theta w(\theta)]^{-1}$
replacing $\Sigma$.

\section{Smoothness and turnover}
\label{sec:smoothness}

In the online (rebalancing) setting the correlation estimate moves slowly from
one period to the next, and we want the portfolio to move slowly with it:
turnover should track \emph{genuine} change in the correlation, not estimation
or sampling noise. We show the weight map is smooth, with a turnover bound, and
that a common-seed Monte-Carlo realisation inherits it.

Fix the abilities $a$ (calibrated once; they drift slowly) and view the weights
as a function of the correlation matrix $C$. Centring performances by $a$, asset
$i$ wins iff $Y = X - a \sim \mathcal{N}(0, C)$ lands in the \emph{fixed}
polyhedral region
\begin{equation}
  A_i = \{\, y : y_i - y_j \le a_j - a_i \ \ \forall j \,\},
  \label{eq:wincone}
\end{equation}
so the weight is
$w_i(C) = \Prob_{Y\sim\mathcal{N}(0,C)}(Y\in A_i) = \int_{A_i}\varphi_C(y)\,dy$,
with $\varphi_C$ the $\mathcal{N}(0,C)$ density.

\begin{theorem}[Smoothness]
\label{thm:smooth}
On the set of positive-definite correlation matrices, $w_i(C)$ is
$C^\infty$ in $C$ (and in $a$). Moreover, if $C_0$ and $C_1$ both have smallest
eigenvalue at least $\lambda > 0$, then
\begin{equation}
  \|w(C_1) - w(C_0)\|_1 \;\le\; \frac{1}{\sqrt2\,\lambda}\,\|C_1 - C_0\|_F,
  \label{eq:lip}
\end{equation}
uniformly in the abilities $a$. The order $1/\lambda$ cannot be improved in
general.
\end{theorem}

\begin{proof}
The region $A_i$ in \eqref{eq:wincone} is independent of $C$. On the
positive-definite cone $\det C$ and $C^{-1}$ are real-analytic, so
$(C, y) \mapsto \varphi_C(y)$ is $C^\infty$ in $C$; its $C$-derivatives are
polynomials in $y$ times $\varphi_C(y)$, which are integrable and locally
dominated uniformly on compact sets. Differentiation under the integral sign
then gives $w_i \in C^\infty$.

For the bound, take a symmetric direction $H$ and write $Y = C^{1/2}Z$ with
$Z\sim\mathcal N(0,I)$ and $A = C^{-1/2}HC^{-1/2}$. The derivative of the
Gaussian log-density in direction $H$ is the score
$s_H = \tfrac12\big(Z^\top A Z - \operatorname{tr}A\big)$, so
$Dw_i(C)[H] = \E\big[\mathbf 1[Y\in A_i]\,s_H\big]$. The regions $A_i$ partition
the sample space up to null ties, hence
\[
  \sum_i \big|Dw_i(C)[H]\big| \;\le\; \E|s_H| \;\le\; \sqrt{\E\, s_H^2}
  \;=\; \frac{\|A\|_F}{\sqrt2} \;\le\; \frac{\|H\|_F}{\sqrt2\,\lambda_{\min}(C)} .
\]
The smallest eigenvalue is concave in $C$, so it stays at least $\lambda$ along
the segment from $C_0$ to $C_1$, and integrating along it gives \eqref{eq:lip}.
None of this depends on $a$. For the order, take three equal-ability assets. Then
$w_1 = \tfrac14 + \tfrac1{2\pi}\arcsin\!\big((1-\rho_{12}-\rho_{13}+\rho_{23})
/(2\sqrt{(1-\rho_{12})(1-\rho_{13})})\big)$, and at an equicorrelation $\rho$,
$\partial w_1/\partial\rho_{23} = 1/\big(2\pi\sqrt3\,(1-\rho)\big)$, while
$\lambda_{\min}(C) = 1-\rho$.
\end{proof}

The Lipschitz constant grows like $1/\lambda$ as $C$ approaches singularity,
because near-degenerate correlation concentrates the density on the tie
boundaries and makes the weights sensitive. This motivates keeping $C$
well-conditioned and regenerating the path ensemble when its effective sample
size collapses.

\paragraph{Finite paths.}
\Cref{thm:smooth} is a statement about the population map $w(C)$.
The realized
common-seed estimator $\widehat w_M(C)$ is piecewise constant in $C$.
It jumps when
a simulated path crosses a tie boundary, so it is not literally Lipschitz.
With
common random numbers, $\widehat w_M(C+\Delta C) - \widehat w_M(C)$ estimates the
population difference $w(C+\Delta C) - w(C)$ with no independent-resampling floor:
its bias is zero given the shared transport, and its variability comes from paths
crossing decision boundaries.

Under a bounded tie-boundary density a path changes winner with probability
$O(\|\Delta C\|_F)$, and each such path moves the weights by $O(1/M)$. The expected
realized turnover is therefore
\[
  \E\,\|\widehat w_M(C+\Delta C) - \widehat w_M(C)\|_1 = O\big(\|\Delta C\|_F\big),
\]
uniformly in $M$, the order of the population motion in \eqref{eq:lip}.

Each weight change fluctuates about its mean with standard deviation
$O(\sqrt{\|\Delta C\|_F/M})$, small relative to the mean when
$M\|\Delta C\|_F \gg 1$, the regime of \Cref{tab:turnover}. Common seeds therefore
reduce the difference noise; they do not make the finite-$M$ map Lipschitz.

\paragraph{Rank deficiency and conditioning.}
The square root is not the inversion it replaces, and the difference keeps
the method well posed where minimum variance is not.
Inversion amplifies small
eigenvalues ($\lambda^{-1}\to\infty$), so a rank-deficient $\Sigma$ makes
$\Sigma^{-1}$ undefined; the root attenuates them ($\sqrt{\lambda}\to 0$), so a
rank-$r$ correlation merely yields draws supported on an $r$-dimensional subspace,
a valid degenerate race whose winning frequencies still lie on the simplex.

Moreover we only ever \emph{multiply} by $C^{1/2}$, never solve with it, and
$\operatorname{cond}(C^{1/2}) = \sqrt{\operatorname{cond}(C)}$, so ill-conditioning
does not propagate.
What degrades near degeneracy is thus not the allocation but
the turnover bound, whose constant grows like $1/\lambda$.
(The symmetric root
$C^{1/2}$ is smooth on the whole positive-definite cone, repeated eigenvalues
included; it loses regularity only as an eigenvalue reaches zero, where it is
H\"older-$\tfrac12$.)

The factor route of
\Cref{sec:computation} removes even this: with
$C = BB^\top + D$, $D = \operatorname{diag}(\psi)$, the idiosyncratic floor bounds
$\lambda_{\min}\ge\min_i\psi_i$, regularizing both the root and the Lipschitz
constant while never forming a dense $C^{1/2}$.\footnote{Rank deficiency is favourable for the estimate: it lowers the effective dimension of the
integrand, the regime in which quasi-Monte-Carlo excels. The eigenvalue (PCA) root
loads variance onto the leading components, so a randomized Sobol' sequence with
its best-equidistributed coordinates assigned to the factor directions (the PCA
construction familiar from quasi-Monte-Carlo pricing) integrates the race
accurately with far fewer paths.}

\paragraph{Common-seed transport.}
We realise $w(C)$ by Monte Carlo with a \emph{fixed} set of standard-normal
seeds $Z_1, \dots, Z_M$ and the symmetric square root $S(C) = C^{1/2}$ (itself
$C^\infty$ on the positive-definite cone): the paths are
$\widehat{Y}_m(C) = S(C)\,Z_m$ and
$\widehat{w}_i(C) = M^{-1}\sum_m \mathbf{1}[\widehat{Y}_m(C) \in A_i]$.
Each
indicator is piecewise constant in $C$, flipping only when a path crosses a face
of $A_i$.

A step $\Delta C$ thus moves the realized weights by two contributions:
the systematic response $O(\|\Delta C\|_F)$ inherited from \Cref{thm:smooth}, and a
fluctuation from the $O(M\,\|\Delta C\|_F)$ boundary crossings, of standard
deviation $O(\sqrt{\|\Delta C\|_F/M})$.
Common seeds keep the second
small: when $\Delta C = 0$ the same seeds give the same winners and
$\Delta\widehat{w} = 0$ \emph{exactly}, whereas fresh resampling carries an
$O(1/\sqrt{M})$ floor whether or not $C$ moved.

The sampling offset cancels in
differences, leaving only the (smaller) crossing term, which shrinks with the path
budget $M$; this is the mechanism behind the incremental (online) update.
The
realized turnover is therefore not zero at finite $M$.
Its sampling component is
far below fresh resampling and vanishes with the path budget, leaving the
population turnover $\|w(C+\Delta C) - w(C)\|_1$.

Quasi-Monte-Carlo can sharpen this difference as well as the level of each
$\widehat{w}(C)$: a moved-boundary difference is itself an integral. For a two-asset
race shared midpoint points give a difference error of at most $1/M$, against a
standard deviation of order $\sqrt{\delta/M}$ for shared iid draws, with $\delta$ the
population change.
For many assets and complicated moving boundaries the gain is
not guaranteed.

\Cref{tab:turnover} shows both along a $60$-step
convex path between two random correlation matrices.

\begin{table}[h]
  \centering
  \caption{Turnover along a $60$-step correlation path ($n = 8$,
  $M = 4\times10^4$). Common-seed transport tracks genuine correlation change;
  fresh resampling carries a noise floor that does not vanish when the
  correlation is held static.}
  \label{tab:turnover}
  \begin{tabular}{lc}
    \toprule
    Quantity & Value \\
    \midrule
    mean $\|\Delta C\|_1$ per step                          & $0.372$ \\
    mean $\|\Delta w\|_1$, common-seed transport            & $0.0043$ \\
    mean $\|\Delta w\|_1$, fresh resampling                 & $0.0145$ \\
    Lipschitz ratio $\|\Delta w\|_1 / \|\Delta C\|_1$ (max) & $0.027$ \\
    static $\Delta C = 0$: transport                        & $0$ (exact) \\
    static $\Delta C = 0$: resampling                       & $0.0157$ \\
    \bottomrule
  \end{tabular}
\end{table}

\section{Turnover: an empirical illustration}
\label{sec:experiments}

Two of the properties show in a plain walk-forward: low turnover (\Cref{thm:smooth}) and well-posedness when names outnumber
observations.
For turnover we trade each estimator forward over the $28$ Dow
constituents with full 2010--2024 daily history (Yahoo Finance) from a $252$-day
warm-up, updating online each day.
Covariances are estimated from log returns and
the portfolio earns simple returns.

Turnover is the mean one-way fraction of the
book traded per day, counting the trades that restore the targets after prices
move, and the net Sharpe charges $10$ basis points on every unit bought or sold,
that is $20$ basis points per unit of reported turnover.

Every method sees the same covariance, an exponentially weighted estimate with a
$60$-day half-life updated daily.
The Thurstone tilt anchors to the equal-weight
benchmark under the one-factor market reference, with full conviction $\phi = 1$,
unit temperature $\beta = 1$, the Gaussian sampler, and $M = 2^{16}$ common-seed
paths.

The abilities are calibrated once at the end of the warm-up and held, so
the daily motion is the full-correlation race responding to the moving estimate
and nothing else.
Minimum variance is the unconstrained $\Sigma^{-1}\mathbf 1$
with ten percent shrinkage toward a scaled identity, and may short.
Hierarchical
risk parity is \citet{lopezdeprado2016}, Schur is the $\gamma = 0.5$ member of
\citet{cotton2024schur}, and risk parity is equal risk contribution
\citep{maillard2010}.

\begin{table}[h]
  \centering
  \caption{Walk-forward over $28$ Dow constituents, 2010--2024. Turnover is the
  mean one-way fraction of the book traded per day, drift included; net Sharpe
  charges $10$ basis points on each side of every trade.}
  \label{tab:dow}
  \begin{tabular}{lccc}
    \toprule
    Method & Turnover & Sharpe & Net Sharpe \\
    \midrule
    Equal weight              & $0.004$ & $0.94$ & $0.93$ \\
    Inverse variance          & $0.006$ & $0.95$ & $0.93$ \\
    Risk parity               & $0.005$ & $0.97$ & $0.95$ \\
    Minimum variance          & $0.046$ & $0.88$ & $0.70$ \\
    Hierarchical risk parity  & $0.035$ & $0.97$ & $0.85$ \\
    Schur ($\gamma=0.5$)      & $0.071$ & $0.95$ & $0.70$ \\
    Thurstone tilt            & $0.008$ & $0.91$ & $0.89$ \\
    \bottomrule
  \end{tabular}
\end{table}

The tilt turns over four to nine times less than HRP, minimum variance and the
seriation-smoothed Schur. Of its $0.008$, the motion of the targets themselves,
which \Cref{thm:smooth} bounds, is $0.007$; the rest restores the targets after
prices move. Equal weight, inverse variance and risk parity turn over less still.
The tilt's gross Sharpe, $0.91$, is below every method in the table except
minimum variance ($0.88$). Its net Sharpe, $0.89$, is below that of equal weight,
inverse variance and risk parity and above that of minimum variance, HRP and
Schur.

\paragraph{Scale.}
The second practical property is feasibility.
Beyond a few hundred names ($n > T$)
the sample covariance is rank-deficient, so the dense \emph{inverse-covariance
formulas} for minimum-variance and maximum-diversification
\citep{choueifaty2008} ($\Sigma^{-1}\mathbf 1$, $\Sigma^{-1}\sigma$) are
undefined; the long-only quadratic program
$\min_{p\in\Delta} p^\top\Sigma p$ still has a solution (the simplex constraints can
remove null directions), though it can be non-unique or unstable.
Only
methods that avoid the dense inverse stay well-behaved.

The factor-form
race never inverts and costs $O(Mnk)$, staying well-posed
and fitting in a few seconds to $n = 3000$.
The factor minimum-variance comparator
in \Cref{tab:scale} solves $\Sigma^{-1}\mathbf 1$ for
$\Sigma = BB^\top + \operatorname{diag}(\psi)$ by the Woodbury identity, with
$\psi$ floored at a thousandth of the mean variance so the inverse exists, and
normalises the signed solution to sum one; it scales likewise, and faster.

\begin{table}[h]
  \centering
  \caption{Fit time (s) on $5$-factor data with a $T=250$ window. The dense
  inverse-covariance formula ($\Sigma^{-1}\mathbf 1$) is undefined once $n \ge T$;
  the factor-form race and the Woodbury factor optimizer remain well-posed and
  scale.}
  \label{tab:scale}
  \begin{tabular}{lcccc}
    \toprule
    $n$  & dense MinVar & Thurstone ($k{=}5$) & factor MinVar & HRP \\
    \midrule
    $250$  & undefined & $0.38$ & $0.01$ & $0.02$ \\
    $1000$ & undefined & $0.90$ & $0.20$ & $0.33$ \\
    $3000$ & undefined & $3.0$  & $1.4$  & $3.2$  \\
    \bottomrule
  \end{tabular}
\end{table}

\Cref{tab:scale} holds the path budget at $M = 2^{16}$ for every $n$, which is
why the fit time is linear in $n$. The win-frequency standard error of a name is
about $\sqrt{w_i/M}$ while the weights themselves are of order $1/n$, so relative
precision degrades like $\sqrt{n/M}$, and holding it fixed means growing $M$ with
$n$.

\section{Forecast combination}
\label{sec:combination}

Because the tilt returns simplex weights from a dependence-adjusted regularizer
without inverting anything (\Cref{thm:objective}), it is naturally a
\emph{forecast combiner}: treat the $K$ base models' forecast errors as the
asset returns of \Cref{alg:tilt} and read off simplex combination weights.

In the
Gaussian tilt the errors enter only through their covariance, so their sign is
immaterial. If the race is instead run on performances directly, as in
\Cref{sec:tail}, those must be losses (absolute or squared error, or an sMAPE
contribution), so that the lowest-loss forecaster wins rather than the most
negatively biased one.
Forecast
combination has a long empirical record of the ``forecast combination puzzle'':
the simple average is hard to beat with an estimated-optimal combination
\citep{bates1969,timmermann2006}, because the optimal weights overfit a noisily
estimated error covariance.

We ran a first study on the M4 competition data \citep{makridakis2020}.
The
base pool is six comparable statistical forecasters (automatic ETS, complex
exponential smoothing, two Theta variants, random walk with drift, and a window
average), fitted to $500$ Yearly, $500$ Quarterly and $400$ Monthly series.
Each
series' per-horizon errors are scaled by its mean absolute level and pooled across
the fitting series.
Bates--Granger uses the pseudoinverse of the sample covariance
of these pooled errors.

The tilt is \Cref{alg:tilt} with the inverse-error-variance
portfolio as benchmark, the independent reference, $\phi = 1$ and $M = 2^{14}$
paths, and it estimates the error covariance with the package's default
exponentially weighted estimator (half-life $60$ rows) run over the stacked errors,
so its estimate depends on the order in which the sampled series are stacked.
The
two methods therefore differ in their covariance estimator as well as in the
combination rule.

\begin{figure}[h]
  \centering
  \includegraphics[width=\textwidth]{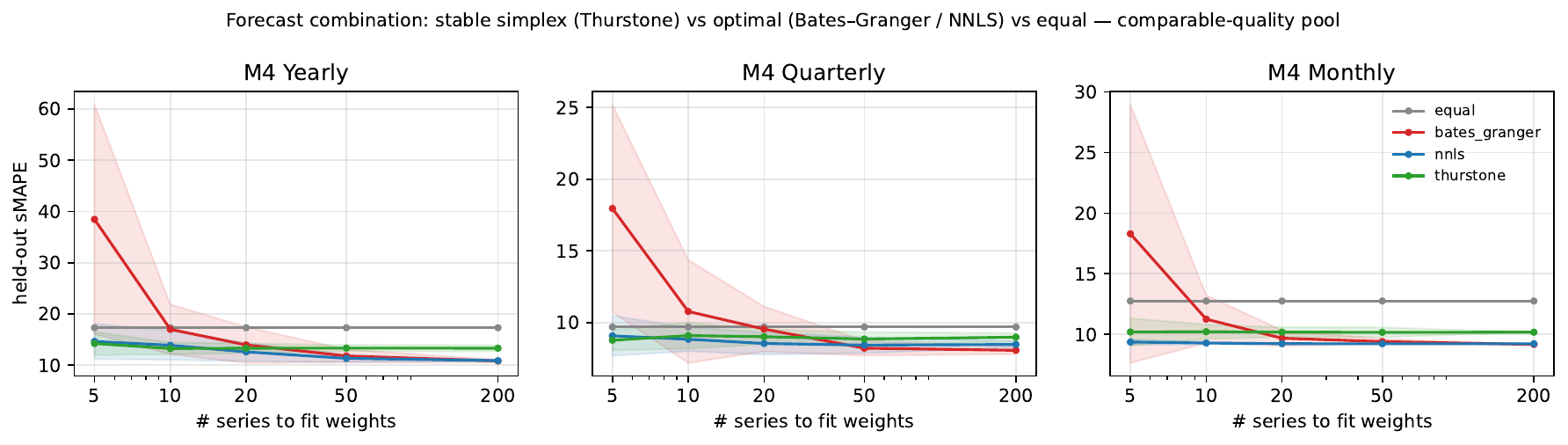}
  \caption{Forecast combination on M4. Held-out sMAPE against the number of series
  used to estimate the combination weights, over a comparable-quality base pool;
  mean $\pm$ one standard deviation across random fitting draws. The dependence tilt
  (Thurstone, green) is best in the small-sample corner of Yearly and Quarterly; non-negative least-squares stacking (blue) is the strong
  general baseline; the variance-optimal Bates--Granger combination (red) overfits
  badly when series are few; the equal-weight average (grey) is dominated.}
  \label{fig:combine}
\end{figure}

Stacking is non-negative least squares on
the scaled forecasts, projected to the simplex.
Weights are estimated on $5$,
$10$, $20$, $50$ or $200$ fitting series, drawn $25$ times at random (once for
Monthly at $200$, where that is the whole fitting pool), and scored
by sMAPE on $200$ held-out series (\Cref{fig:combine}).
The number of fitting
series is varied because the puzzle is a small-sample effect.
The results show a
bias--variance crossover.

The variance-optimal Bates--Granger
combination ($w \propto \Sigma_e^{-1}\mathbf 1$) is wild when series are few and
settles only once the error covariance is well estimated; the equal-weight
average is dominated; non-negative least-squares stacking \citep{breiman1996}
is a strong, stable baseline.
The dependence tilt is best on level where forecasters are of comparable quality
and the fitting data is scarce (M4 Yearly at five and ten series, Quarterly at
five), and there it also varies less across fitting draws than stacking. On
Monthly, and wherever fitting data is plentiful, stacking or Bates--Granger is
better.

Where one method dominates the pool, concentration wins and stacking takes over.
The tilt is a stable small-sample member of the
combination family, not a uniformly better combiner.

\section{Related work}
\label{sec:related}

The tilt touches several literatures. We group them by the question each
answers.

\paragraph{Choice and ranking.}
The Thurstonian (probit) model \citep{thurstone1927} and the Luce
\citep{luce1959} / Bradley--Terry \citep{bradleyterry1952} /
Plackett--Luce \citep{plackett1975} family are the two classical accounts of
probabilistic choice, differing on independence of irrelevant
alternatives; our allocator is the Thurstonian side of that dichotomy applied to
portfolio weights (\Cref{sec:choice,sec:luce}).

\paragraph{The racing inverse.}
Assigning winning probabilities to multi-entrant contests and inverting them to
relative abilities is treated by \citet{harville1973} and, on a lattice with
exact tie handling, by \citet{cotton2021}. The shared-field form we use
\citep{cotton2026inversion} extends the linear-time forward and inverse maps to
factor and hierarchical dependence, and drives calibration.

\paragraph{Capitalization weighting and robust portfolios.}
The CAPM \citep{sharpe1964}, Roll's critique \citep{roll1977} and its
correlation-aware refinements \citep{prono2009}, fundamental indexing
\citep{hsu2006}, covariance shrinkage \citep{ledoitwolf2004},
tracking-error analysis \citep{roll1992}, and the Markowitz optimization
baseline \citep{markowitz1952} are taken up where they bear on the argument
(\Cref{sec:capm,sec:robust}).

\paragraph{Benchmark-relative and tail-aware allocation.}
Black--Litterman \citep{black1992} and entropy pooling \citep{meucci2008}
tilt a benchmark by views, the first through a linear inverse of a covariance on
returns, the second by re-weighting scenarios and re-optimising.
Scenario CVaR
minimisation \citep{rockafellar2000} and hierarchical equal risk contribution
\citep{raffinot2018} reach the tail without inverting a covariance, by a
linear program and by downside bisection.
The tilt sits between them.

It anchors
like Black--Litterman, takes a dependence view that may be a tail view like
entropy pooling, and reaches the tail like the scenario methods, but through a
deterministic inverse from the benchmark and a forward race, with no program
re-solved and no tree re-cut at each step (\Cref{sec:markowitz,sec:tail}).
Hierarchical risk parity \citep{lopezdeprado2016}, the Schur-complementary
family \citep{cotton2024schur}, risk parity \citep{maillard2010} and
maximum diversification \citep{choueifaty2008} are the inversion-free and
covariance-based comparators of \Cref{sec:experiments}.

\paragraph{Long-only allocation as regularized regression.}
Long-only mean--variance is a non-negative regression: the tangency weights are the
coefficients of regressing a constant on excess returns \citep{brittenjones1999},
and the no-short constraint itself acts like covariance shrinkage
\citep{jagannathanma2003}.
The stable, scalable members of this family penalise
that regression: $\ell_1$ for sparse, stable portfolios \citep{brodie2009},
portfolio-norm constraints \citep{demiguel2009norms}, and gross-exposure
($\ell_1$) constraints for vast universes \citep{fan2012}.

The dependence tilt is
the \emph{entropic} member: it returns simplex weights under a dependence-adjusted
entropy regularizer (\Cref{thm:objective}) rather than an $\ell_1$/$\ell_2$ penalty,
and obtains them without solving the constrained least-squares program.
The same
machinery is a general tool for stable non-negative (simplex) regression: it shares
weight among collinear regressors (\Cref{lem:redundancy}), stays smooth under
streaming updates (\Cref{thm:smooth}), and is well-posed when regressors outnumber
observations.
Forecast combination and model stacking \citep{breiman1996,
timmermann2006}, where stable combinations are known to beat the
least-squares-optimal one, are the natural application; \Cref{sec:combination}
reports a study on M4.

\paragraph{Perturbed optimizers.}
The identity ``weights equal the gradient of an expected maximum'' is the
random-utility social-surplus construction \citep{mcfadden1981, williams1977}
and, in machine learning, the perturbed-optimizer / differentiable-argmax
framework \citep{berthet2020}. Gumbel perturbations give the
entropy-regularized softmax; our Gaussian, correlation-bearing perturbation gives
the correlation-aware regularizer of \Cref{thm:objective}.

\section{Discussion}
\label{sec:discussion}

The notion of an implied race, or implied contest, for a portfolio is now practical
for large portfolios and for a class of correlation structures: independent,
factor, block, nested and tree \citep{cotton2026inversion}. A long-only
portfolio can be read as the winning probabilities of such a race, and the
abilities behind it recovered at a cost linear in the number of assets.

Dependence tilting to address tail risk is an application of this, and the one we
have illustrated. The tilt is long-only and feasible without optimization and never
inverts a covariance. It reproduces a chosen benchmark by construction, tilts only in
response to correlation, and solves a correlation-aware regularized program
(\Cref{thm:objective}) whose weights vary smoothly enough (\Cref{thm:smooth}) to
bound turnover and allow cheap online updates.

Open questions include the choice of reference correlation $C_{\mathrm{calib}}$
(diagonal versus market) and of $\phi$; the treatment of estimation error in the
abilities, a Thurstonian analogue of covariance shrinkage; and using
$C_{\mathrm{tilt}}$ to express an explicit correlation view rather than the sample
estimate. The temperature of \Cref{lem:temperature} sharpens selection by strength
and so limits the weight that leaks to weak names, at the cost of greater
sensitivity to the strengths, not to the correlation.

The tail-consistency result (\Cref{lem:tail}, \Cref{rem:anysim}) suggests driving
the race with an online \emph{downside} covariance (lower-partial-moment) estimator,
which \Cref{fig:tail} shows recovers almost all of the effect, with the full
tail-dependent simulation reserved for the residual. Estimating that downside covariance robustly and online, and measuring whether
the tail-aware tilt pays out of sample on drawdown and expected shortfall rather
than Sharpe, are left for later work. They are two among many questions the
contest view opens.

\begingroup\sloppy
\bibliographystyle{plainnat}
\bibliography{refs}
\endgroup

\end{document}